%% file: main.tex
\documentclass[conference]{IEEEtran}
\IEEEoverridecommandlockouts

\usepackage{amsmath,amssymb,amsfonts}
\usepackage{algorithm}
\usepackage{algorithmicx}
\usepackage[noend]{algpseudocode}
\usepackage{graphicx}
\usepackage{textcomp}
\usepackage{xcolor}
\usepackage{soul}
\usepackage{multirow}
\usepackage{colortbl}
\usepackage{color,soul}
\usepackage{array}
\usepackage{booktabs}
\usepackage{longtable}
\usepackage{tabularx}
\usepackage[para,online,flushleft]{threeparttable}
\usepackage{array} 
\usepackage{url}
\usepackage[normalem]{ulem}
\usepackage{float}
\usepackage{makecell}
\usepackage{xspace}
\usepackage{colortbl}
\usepackage{lipsum}
\usepackage{comment}
\usepackage{tikz}
\usetikzlibrary{positioning}
\usepackage{tcolorbox}
\usepackage{dblfloatfix}
\usepackage{enumitem}
\usepackage{tcolorbox}
\usepackage{multicol}
\usepackage{lipsum}

\usepackage{fontawesome5}

\usepackage{listings}
\lstdefinelanguage{json}{
  basicstyle=\ttfamily\scriptsize,
  showstringspaces=false,
  breaklines=true,
  columns=fullflexible,
  morestring=[b]",
  morecomment=[l]{//},
  morecomment=[s]{/*}{*/}
}

\def\BibTeX{{\rm B\kern-.05em{\sc i\kern-.025em b}\kern-.08em
    T\kern-.1667em\lower.7ex\hbox{E}\kern-.125emX}}
\newcommand{\hlc}[2][yellow]{{%
    \colorlet{foo}{#1}%
    \sethlcolor{foo}\hl{#2}}%
}    

\newcommand*\circled[1]{\tikz[baseline=(char.base)]{\small{\textbf{
			\node[shape=circle,fill,inner sep=0.5pt] (char) {\textcolor{white}{#1}};}}}}

\newif\ifcomment\commentfalse
\ifcomment

\DeclareRobustCommand{\jin}[1]{\hlc[lightgray]{[#1]$_\text{Jin}$}}
\DeclareRobustCommand{\removed}[1]{\hlc[lightgray]{[#1]$_\text{Removed}$}}
\DeclareRobustCommand{\added}[1]{\hlc[lime]{#1$_\text{[Added]}$}}
\newcommand{\athena}[1]{\hlc[cyan!50]{Athena: #1}}
\newcommand{\sadra}[1]{\hlc[orange]{[#1]$_\text{SS}$}}
\newcommand{\rini}[1]{\hlc[pink]{Rini: #1}}
\newcommand{\neno}[1]{\hlc[yellow]{Neno: #1}}
\newcommand{\saad}[1]{{\color{blue}(Saad: #1)}}
\else 
\newcommand\rini[1]{}
\newcommand\jin[1]{}
\newcommand{\removed}[1]{}
\DeclareRobustCommand{\added}[1]{\hlc[lime]{#1$_\text{[Added]}$}}
\newcommand\athena[1]{}
\newcommand\sadra[1]{}
\newcommand\neno[1]{} 
\newcommand\saad[1]{}
\fi

\newcommand{\mypara}[1]{%
  \par
  \noindent\textit{#1}%
}
\newcommand{\TSAR}{\faCrown\xspace\textsc{tsar}\xspace}
\DeclareRobustCommand{\tsar}{\textsc{tsar}\xspace}
\newcommand{\moduleIC}{$M_{IC}$\xspace}
\newcommand{\moduleAR}{$M_{AR}$\xspace}
\newcommand{\moduleCA}{$M_{CA}$\xspace}
\definecolor{factorcolors}{RGB}{197, 165, 230}
\newcolumntype{M}[1]{>{\centering\arraybackslash}m{#1}}

\definecolor{lightgray1}{RGB}{245,245,245}
\definecolor{lightgray2}{RGB}{235,235,235}
\definecolor{lightgray3}{RGB}{225,225,225}

\newcommand{\mybox}[3]{%
  \begin{tcolorbox}[
    arc=8pt,
    colback=white,
    colframe=gray!60,
    boxrule=1pt,
    left=1pt,
    right=5pt,
    top=1pt,
    bottom=1pt,
  ]
    \colorbox{lightgray1}{\parbox{\dimexpr\textwidth}{%
      #1
    }}
    
    \colorbox{lightgray2}{\parbox{\dimexpr\textwidth}{%
      #2
    }}
    
    \colorbox{lightgray3}{\parbox{\dimexpr\textwidth}{%
      #3
    }}
  \end{tcolorbox}
}

\begin{document}
\title{
\TSAR: Tracing Sustainability in ARchitectures
}
\author{
\IEEEauthorblockN{1\textsuperscript{st} Jincheng He}
\IEEEauthorblockA{\textit{Computer Science Department} \\
\textit{University of Southern California}\\
Los Angeles, United States \\
jinchenh@usc.edu}
\and
\IEEEauthorblockN{2\textsuperscript{nd} Saad Shafiq}
\IEEEauthorblockA{\textit{Computer Science Department} \\
\textit{University of Southern California}\\
Los Angeles, United States \\
sshafiq@usc.edu}
\and
\IEEEauthorblockN{3\textsuperscript{rd} Zeinabsadat Saghi}
\IEEEauthorblockA{\textit{Computer Science Department} \\
\textit{University of Southern California}\\
Los Angeles, United States \\
saghi@usc.edu}
\and
\IEEEauthorblockN{4\textsuperscript{th} Sadra Sabouri}
\IEEEauthorblockA{\textit{Computer Science Department} \\
\textit{University of Southern California}\\
Los Angeles, United States \\
sabourih@usc.edu}
\and
\IEEEauthorblockN{5\textsuperscript{th} Souti Chattopadhyay}
\IEEEauthorblockA{\textit{Computer Science Department} \\
\textit{University of Southern California}\\
Los Angeles, United States \\
schattop@usc.edu}
\and
\IEEEauthorblockN{6\textsuperscript{th} Nenad Medvidovic}
\IEEEauthorblockA{\textit{Computer Science Department} \\
\textit{University of Southern California}\\
Los Angeles, United States \\
neno@usc.edu}
}

\maketitle

\begin{abstract}
\input{sections/abstract}
\end{abstract}

\begin{IEEEkeywords}
Software architecture, Software maintenance, Software quality, Software sustainability, Architectural recovery, Architectural smell, Repository mining
\end{IEEEkeywords}

\input{sections/introduction}
\input{sections/background}
\input{sections/method}

\input{sections/evaluation}

\input{sections/results}
\input{sections/discussion}

\input{sections/limitation}
\input{sections/conclusion}

\newpage

\bibliographystyle{IEEEtran}

\bibliography{main}

\clearpage
\end{document}

%% file: sections/abstract.tex
\looseness-1 Software sustainability encompasses long-term maintainability and adaptability concerns that affect how software evolves and endures.
Sustainability is particularly critical at the architectural level because untracked architectural evolution and decay significantly increase maintenance complexity and impair a system’s evolvability.
However, no existing framework provides this traceability between sustainability in architecture. 
This paper presents \tsar, a novel framework that leverages an LLM classifier using prompt engineering and enriched context to identify sustainability concerns in software issues and links the identified issues to architectural artifacts.
To evaluate \tsar, we extracted 2,548 issues with architectural implications from 12 high-profile GitHub projects. We classified them according to sustainability concerns, achieving a macro precision of 83.28\% and macro recall of 84.22\% against a manually classified ground truth.\sadra{for simplicity I suggest mentioning f1-macro here only} Moreover, by linking those issues to architectural artifacts, \tsar reveals how addressing sustainability concerns correlates significantly with architectural changes and known symptoms of architectural decay (i.e., architectural smells). 
Ultimately, \tsar provides an LLM-based approach that gives developers clearer insight into sustainability concerns, supporting more informed architectural evolution.

%% file: sections/introduction.tex
\section{Introduction}
\label{sec:introduction}

Originally emphasizing the balance between environmental concerns and economic growth~\cite{1987-sustainability-definition-UN}, the concept of \emph{sustainability} has increasingly been applied to software engineering (SE). Software sustainability denotes a system’s capacity to endure and evolve over an extended period~\cite{2015-sustainability-Patricia, 2018-sustainability-Patricia, 2023-sustainability-article-patricia}, emphasizing the system's longevity, evolvability, and maintainability~\cite{koziolek_sustainability_2011}.
Despite its growing relevance, sustainability is often neglected in software development~\cite{2022-sustainability-general-noman}. Such neglect can result in systems that are costly to maintain, difficult to evolve, and prone to degradation over time~\cite{2018-sustainability-architecture-venters}, underscoring the importance of incorporating sustainability into SE practice.

\looseness-1
It has been argued that software sustainability is best realized by design, with software architecture providing the most appropriate abstraction~\cite{2018-sustainability-architecture-venters, 2017-sustainability-architecture-capilla, 2024-sustainability-general-patricia}.
The fundamental principles of architectural design stress that a well-managed architecture allows the system to evolve efficiently, ensures the system's longevity, and enables the system to adapt to ever-changing needs and requirements~\cite{2009-software-book}. In principle, this conveniently aligns with the core sustainability concerns (e.g., maintainability)~\cite{koziolek_sustainability_2011}.
However, in practice, the changes to architectural design are often undocumented, inconsistently managed, and insufficiently traced~\cite{2024-sustainability-general-patricia,2008_design_decision_not_documented_jansen, 2018-RecovAr, 2025-software-sustainability-keynote-patricia}.

This becomes particularly problematic for sustainability concerns: without tracing these concerns to guide architectural design and changes, architects cannot assess whether their decisions preserve or undermine sustainability. Over time, this disconnect leads to ungoverned architectural changes, and architectural decay emerges unnoticed, hampering maintenance and evolution.

Closing this gap between the need to trace sustainability in architectures and the current lack of requisite traceability tools requires three major ingredients. In turn, these three ingredients have driven our research hypotheses.

\circled{1}~\textit{Precise identification of sustainability concerns in software systems} -- 
Sustainability concerns have been defined in international standards~\cite{ISO25010-2011,ISO25010-2023,ISO25019-2023} and in prior studies~\cite{2015-sustainability-Patricia, 2018-sustainability-Patricia, 2017-sustainability-nina-patricia,  2020-sustainability-qa-mapping-patricia, 2021-SAF-sustainability-architecture-framwork-gupta-patricia, 2024-SSAF-sustainability-architecture-framwork-noman}. Yet development artifacts such as issue reports (``issues'' hereafter) often express these concerns implicitly, making them difficult to extract reliably at scale. 
Manual inspection demands extensive effort~\cite{2013-manual-classification-weakness, 2022-rule-based-classification-weakness} while traditional natural language processing (NLP) techniques 
yield broad or vague categories~\cite{2018-topic-modeling-weakness} that are difficult to interpret into sustainability concerns. 
We posit that large language models (LLMs) can be leveraged to capture semantic nuance and naturally support extracting such concerns from natural language artifacts~\cite{2020-gpt-intro-advantage}.

\circled{2}~\textit{Accurate recovery of architectural information} -- Understanding how sustainability concerns manifest in system evolution requires up-to-date architectural views and detectable indicators of architectural decay (i.e., architectural smells~\cite{2018-smell-issue}). Existing tools (e.g., those integrated into the ARCADE workbench~\cite{2020-arcade}) provide this information and enable architectural comparison across system {versions}. However, these tools' analyses are  sensitive to the granularity of input data and tend to introduce noise into results when applied to either very large version patches (e.g., many modified files) or to small, individual {commits}~\cite{2018-smell-issue}. As we will show, choosing an appropriate analysis granularity-level is essential for reliably tracing sustainability concerns. We posit that existing tools can be tailored to specifically capture the architectural artifacts relevant to sustainability, at an appropriate level of granularity. 

\circled{3}~\textit{Precise linking of concerns, architectural changes, and decay} -- 
Existing tools typically associate an architectural change introduced in a given system version with all issues whose resolution previously impacted the relevant system elements (e.g., files). 
While this information can be useful to engineers trying to pinpoint the introduction of architectural smells into the system, this practice artificially inflates the number of perceived issue-change relationships. Furthermore, current tools fail to capture dependency changes across versions, which can actually obscure the underlying causes of architectural decay. We posit that the existing capabilities can be used as a starting point for a mechanism that associates only the relevant issues with architectural changes while also capturing the corresponding dependency changes.

To  address the outlined needs and test the resulting hypotheses, we introduce a novel  framework, \tsar, the first end-to-end LLM-driven software architecture sustainability tracer. \tsar comprises the following three key components: \circled{1}~\textit{Issue Classification}: leverages LLM to classify commonly reported issues in a software system into relevant sustainability concerns; \circled{2}~\textit{Architecture Recovery}: tailors an existing architecture analysis workbench~\cite{2020-arcade} to recover and compare a system's architectural versions before and after each issue's resolution; and \circled{3}~\textit{Concern-Architecture
Mapping}: aligns a system's file-level changes from each issue's patch data (code changes to resolve issues) with the corresponding architectural changes and detected decay. \tsar thereby links the LLM-classified issues to their precise architectural impact. 

We evaluated \tsar on 12 high‐profile GitHub projects from four organizations, recovering 1,161 historical architecture versions and manually annotating 500 issues. The framework achieved 83.28\% macro‐precision and 84.22\% macro‐recall, matching or outperforming comparable recent studies on automated issue classification~\cite{compare-classification-1, compare-classification-2, compare-classification-3, compare-classification-4, compare-classification-5, compare-classification-6, compare-classification-7, 2022-NLBSE-tool-competition, 2023-NLBSE-tool-competition, 2024-NLBSE-tool-competition}. It also revealed statistically significant associations between sustainability concerns and architectural evolution and decay~\cite{2018-smell-issue, 2016-sustainability-smell}.

Our contributions are three-fold.
\begin{itemize}
  \looseness-1 \item \textit{First end-to-end LLM-driven sustainability tracer}: \tsar accurately classifies issues into relevant sustainability concerns and maps them to architectural changes and smells.
  \item \textit{Empirical insights}: Analysis of 12 projects (1,161 versions, 2,548 architecturally significant issues) uncovers how different concern types correlate with architectural decay and repair.
  \item \textit{Curated dataset}: Public release of 2,548 issues automatically classified by \tsar,\footnote{Code and data are available at: \url{https://figshare.com/s/3d8d0fcf84d45705b560}.} 500 issues manually classified (evaluation set), 
  recovered architectures for 1,161 system versions, and concern–architecture mappings.
\end{itemize}

%% file: sections/background.tex
\label{sec:background}
\section{Related Work}
\subsection{Sustainability Concerns in Issues}
\label{sec:background_concern}


\looseness-1 Prior research has characterized sustainability into four core dimensions~\cite{2014-sustainability-definition-razavian}: (1)~\emph{social} supports and maintains user communities; (2)~\emph{economic} preserves capital and value; (3)~\emph{environmental} protects natural resources to improve human welfare; and (4)~\emph{technical} ensures long‐term system viability through maintainability and evolvability.
Subsequent work~\cite{2018-sustainability-Patricia, 2020-sustainability-qa-mapping-patricia}  mapped these dimensions into specific concerns by leveraging software quality attributes 
from ISO/IEC~25010:2011 standards~\cite{ISO25010-2011} and use the mapping to build frameworks for sustainability-aware architectural design~\cite{2015-sustainability-Patricia,2018-sustainability-Patricia, 2024-sustainability-general-patricia,2020-sustainability-qa-mapping-patricia,2021-SAF-sustainability-architecture-framwork-gupta-patricia}.
This mapping yields 13 sustainability concerns: eight derived from product quality characteristics (performance efficiency, reliability, usability, compatibility, portability, security, functional suitability, maintainability) and five derived from quality-in-use characteristics (effectiveness, efficiency, satisfaction, freedom from risk, context coverage).

ISO/IEC~25010:2011 has since been withdrawn and replaced by updated standards: ISO/IEC~25010:2023 for product quality~\cite{ISO25010-2023} and ISO/IEC~25019:2023 for quality-in-use~\cite{ISO25019-2023}. These revisions streamline and reorganize the quality models, consolidating the five quality-in-use characteristics into three (beneficialness, freedom from risk, acceptability) and refining the product quality characteristics (e.g., replacing usability with interaction capability, expanding portability into flexibility, and adding safety). These updates provide a more modern and coherent basis for interpreting software sustainability. 

Although these standards comprehensively define sustainability concerns,\saad{make transition smoother} the existing work that focuses on identifying them in issues, only uses a narrow subset of concerns~\cite{compare-classification-1, compare-classification-2, compare-classification-3, compare-classification-4, compare-classification-5, compare-classification-6, compare-classification-7, 2022-NLBSE-tool-competition, 2023-NLBSE-tool-competition, 2024-NLBSE-tool-competition, 1976-maintenance-tasks, 2024-Hassan-classification-sustainability-two-category, 2019-lima-dataset-requirement-classification}.
%
Our work overcomes the limitation by classifying issues against a comprehensive set of sustainability concerns defined in the up-to-date standards~\cite{ISO25010-2023, ISO25019-2023}.

\subsection{Architectural Traceability}
\label{sec:background_traceability}
Tracing sustainability in architecture requires linking issues involving sustainability concerns to historical architectural evolution, and identifying signals of decay help architects assess and sustain architectural quality. Previous studies~\cite{2018-RecovAr,2018-smell-issue,2018-issue-decision} link issues to architectural artifacts; most notably, RecovAr~\cite{2018-RecovAr} explicitly traces the \emph{architectural deltas} (i.e., component additions, removals, component-level file additions, moves, and removals).
However, two methodological limitations make RecovAr unsuitable for precise issue-architecture traceability in our study. 

First, RecovAr does not perform a strict issue-change mapping. When analyzing architectural deltas between two consecutive versions (e.g., v1.0 to v2.0), RecovAr links the deltas to all issues labeled ``fixed in v2.0'', including issues fixed before v1.0. This coarse-grained version labeling serves well for their goal of identifying potential multi-issue architectural decisions but can incorrectly attribute earlier development activity to later architectural evolution.


Second, RecovAr’s architectural deltas are restricted to component-level structural changes derived from architecture recovery techniques. These techniques abstract away dependency-level changes (e.g., added or removed imports, calls), preventing RecovAr from detecting them, thereby hindering accurate tracing between issues and dependency-based architectural smells.



\looseness-1
To overcome these limitations, \tsar delivers precise traceability between issues and architectural evolution by aligning issues with the exact architecture versions before and after the issue’s resolution, ensuring that only issues whose changes occur within the version boundary contribute to the architectural deltas observed for that version. 
In addition, \tsar extends architectural delta detection by incorporating dependency-level deltas, addressing a key source of architectural evolution ignored in prior work. 

%% file: sections/method.tex
\section{\tsar's Methodology}
\label{sec:method}

\begin{figure}[b!]
\vspace{-5mm}
    \centering
    \includegraphics[width=0.45\textwidth]{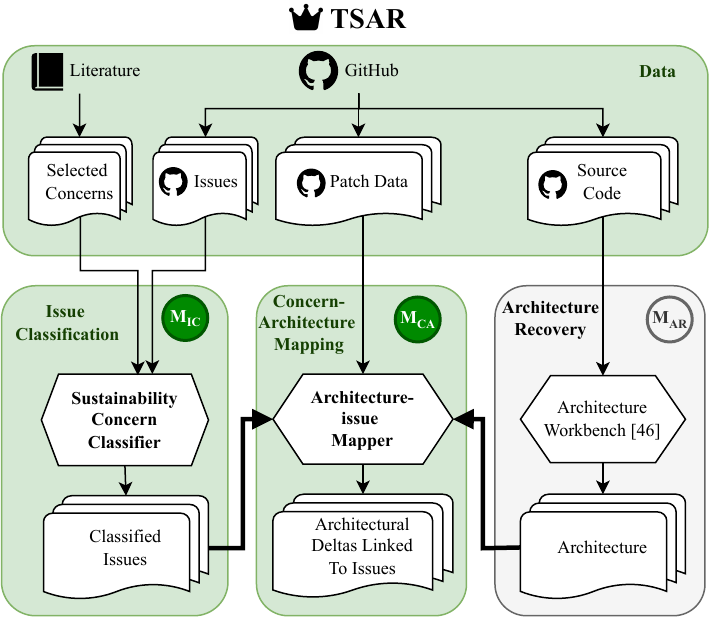}
        \vspace{-2mm}
\caption{Overview of \tsar. \moduleIC~and \moduleCA~contain the components that we implement (green) while \moduleAR~tailors an off-the-shelf (gray) workbench~\cite{2020-arcade}.}
    \label{fig:framework}
\end{figure}

Our framework, \tsar (\textsc{\uline{t}}racing \textsc{\uline{s}}ustainability in \textsc{\uline{ar}}chitectures) seeks to classify implementation issues and their impact on sustainability concerns, trace their influence on architectural deltas, and assess whether the changes embodied in the deltas are associated with architectural decay. As depicted in Fig.~\ref{fig:framework}, \tsar achieves this goal by taking several inputs: \emph{sustainability concerns} selected from literature, as well as \emph{issues}, \emph{patch data} (i.e., code changes to resolve issues), and the corresponding system \emph{source code} from software repositories.
These inputs are passed to three modules in \tsar:
(1)~Issue Classification  (\moduleIC) uses an LLM to classify the issues impacting sustainability concerns; (2)~Architecture Recovery  (\moduleAR) adapts the ARCADE workbench~\cite{2020-arcade} to recover {architectures} from source code and detect architectural smells; and (3)~Concern-Architecture Mapping  (\moduleCA) links classified {issues} to the corresponding architectural deltas using patch data. 

This section  elaborates each component with the help of an example real-world system, which is introduced next.

\subsection{Example System}
\label{sec:method_example}
\sadra{Let's not make it a subsection, instead empth or textbf it so each subsection is mapped to one module.}
\begin{figure*}[t!]
    \centering
    \includegraphics[width=1\linewidth]{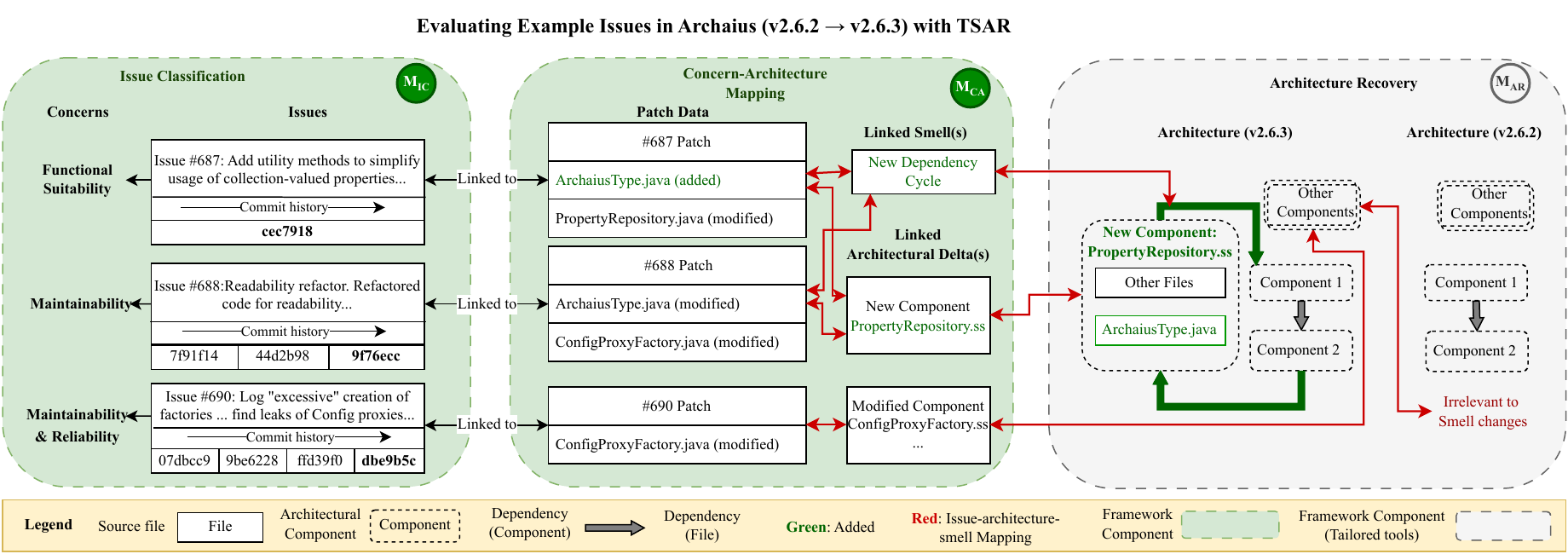}
    \vspace{-4mm}
    \caption{An excerpt of issues from Archaius illustrating the workflow of \tsar}
    \label{fig:workflow}
    \vspace{-4mm}
\end{figure*}

We use the \textit{Netflix Archaius} system as a running example to illustrate \tsar.
Archaius is an open-source, dynamic, multi‐source property management framework that supports prioritized configuration sources. Its extensible plugin architecture and rapid release cadence (175 versions, 759 issues over $\sim$12 KLOC) continually surface maintainability, reliability, and performance efficiency concerns, which are key aspects of software sustainability.
All necessary inputs required by \tsar, including Archaius' source code, issues, and associated patch data are publicly available on GitHub. 

We present three representative issues addressed between versions $v2.6.2$ and $v2.6.3$ below with their original GitHub titles and partial issue information in natural language:

\mybox{
  \textbf{\#687} \textbf{Title:} ``Add utility methods to simplify usage of collection-valued properties.'' 
  
  \textbf{Description:} ``Adds some syntactic sugar to simplify usage.''
}{
  \textbf{\#688} \textbf{Title:} ``Readability refactor.'' 
  
  \textbf{Description:} ``Code is now longer, but less convoluted and with less anonymous nested things. Cleaned up compiler warnings.''
}{
  \textbf{\#690} \textbf{Title:} ``Log excessive creation of factories and proxies.'' 
  
  \textbf{Description:} ``Add logging to help users find leaks of Config proxies and their factories.''
}

\noindent We select these issues to illustrate concerns that are related to Archaius' architectural sustainability. 

\subsection{\tsar's Issue Classification ($M_{IC}$)}
\label{sec:method_classification}

\moduleIC ~aims to extract and classify sustainability concerns embedded within system issues. 
We use an LLM because these models are well suited for natural-language understanding and zero/few-shot classification.

By leveraging the definitions of sustainability concerns from  standards (Section~\ref{sec:background_concern}),
we built a binary classifier for each concern using a prompt‑based approach. 
In each classifier’s prompt, we first embedded the formal definition and then iteratively refined the prompt by adding disambiguation rules (e.g., handling runtime failures and exceptions relates to reliability instead of functional suitability) and clarification instructions (e.g., summarize the primary goal of the issue). 
Each prompt is structured as follows:
\begin{itemize}[leftmargin=*]
  \item \emph{\uline{Classification goal}}: The overall goal of the classifier, e.g., ``classify each issue according to whether it explicitly focuses on reliability concerns'';
  \item \emph{\uline{Definition}}: Formal definition of the concern with subcategories, e.g., ``The ability of a system to perform specified functions under specified conditions for a specified period of time without interruptions and failures'' (reliability).
  \item \emph{\uline{Issue Data}}: JSON data that includes issue titles, descriptions, comments, and associated commit messages with explanations of how they are structured in the JSON file.
  \item \emph{\uline{Classification Instructions}}: Statements such as, ``Summarize the primary goal of the issue'', ``Provide the detailed reason and evidence for your classification'', etc.;
  \item \emph{\uline{Disambiguation Rules}}: The definitions of other concerns and how to deal with edge cases, e.g., ``Mark FALSE if the goal is functional suitability, such as correcting logic, fixing incorrect output, or adding missing functionality. Reliability is about failures during operation, not incorrect logic.'', etc.;
  \item \emph{\uline{Output-Format Instructions}}: Statements such as, ``Present all results as a Markdown table, one row per issue.''

\end{itemize}
\looseness-1 By first defining the concern, then instructing the model to summarize the issue, apply disambiguation rules, and explain its decision, the prompt shows the LLM how to classify issues step by step. This design encourages chain-of-thought  reasoning~\cite{wei2022chain} and leverages few-shot-style prompting~\cite{2020-few-shot-learning, 2024-few-shot-prompting} to improve the precision with which concerns are identified.

Equipped with the prompts, the classifiers then produced the identified concerns with reasoning for each issue. For instance, the three issues discussed above and shown in Fig.~\ref{fig:workflow} were classified and their primary goals elaborated as follows:
\begin{itemize}[leftmargin=*]
  \item \#687 - \emph{\uline{Functional Suitability}}: ``Adds utility methods (“syntactic sugar”) to work with list/set/map properties, making collection-valued properties easier to use and configuration tasks simpler, which directly improves functional appropriateness for users.''
  \item \#688 - \emph{\uline{Maintainability}}: ``Splitting code into self-contained methods with a single objective and cleaning compiler warnings, which directly targets code clarity and ease of modification, i.e., maintainability.''
  \item \#690 - \emph{\uline{Maintainability}} and \emph{\uline{Reliability}}: ``Explicitly improving diagnosability of leaks, a maintainability/analysability concern'' and ``Explicitly targets diagnosing resource leaks that can cause degraded operation and availability.''
\end{itemize}

Finally, we passed the classified issues to~\moduleCA, along with their associated patch data obtained from GitHub for concern-architecture mapping (elaborated in Section~\ref{sec:method_mapping}).


\subsection{\tsar's Architecture Recovery (\moduleAR)}
\label{sec:method_recovery}

\moduleAR~recovers architectural views of the system and detecting architectural smells across versions, thereby enabling architectural change analysis. For example, in Fig.~\ref{fig:workflow}, the issues under analysis are resolved between $v2.6.2$ and $v2.6.3$. Using \moduleAR, we (1)~recover the architectures for both versions, (2)~compute the architectural deltas between them (e.g., added, removed, or reorganized components), and (3)~detect any newly introduced or eliminated architectural smells. Together, these steps allow us to trace each issue’s structural impact (architectural changes) and quality impact (smells) on the system’s evolving architecture.


To this end, we leverage the ARCADE workbench's~\cite{2020-arcade} implementation of the ACDC architecture recovery technique~\cite{2000-recovery-acdc} and  integrated smell detector~\cite{2018-smell-issue}. 
We selected ACDC due to its deterministic, dependency-based componenting and high accuracy~\cite{2015-recovery-compare}. 
ACDC takes source files components related files into architectural components based on their structural patterns (e.g., file-level dependencies)~\cite{2000-recovery-acdc}.
For instance, \moduleAR ~in Fig.~\ref{fig:workflow} depicts the recovered architectures for both versions $v2.6.2$ and $v2.6.3$. In $v2.6.2$, the system comprises Components 1, 2, and ``others'' (details elided for simplicity). In version $v2.6.3$, a new component emerges, anchored by the newly added file \texttt{ArchaiusType.java}.

ARCADE's smell detector then processes both recovered architectures. In our work, we have focused on five architectural smells. Table~\ref{tab:smell_definition} summarizes the  patterns underlying each smell and the smells' implications~\cite{2016-sustainability-smell}.
\moduleAR~in Fig.~\ref{fig:workflow} illustrates a  Dependency Cycle smell in the recovered architecture of $v2.6.3$. The smell involves \texttt{Component 1} and \texttt{Component 2} along with the newly introduced component \texttt{PropertyRepository.ss} (denoted with bolded arrows).

\begin{table}[t!]
  \centering
  \caption{Architectural Smells and Interpretations}
    \small
    \begin{tabular}{>{\raggedright\arraybackslash}p{5.5em}p{20em}}
    \toprule
    \textbf{Smell} & \textbf{Explanations~\cite{2018-smell-issue}} \\
    \midrule
    Dependency Cycle (DC) & The dependencies between components form a cycle that violates the principle of modularity. \\
    \midrule
    Link Overload (LO) & The interface of a component has an excessive number of dependencies, complicating maintenance. \\
    \midrule
    Unused Interface (UI) & An interface of a component is not used in any other component, adding unnecessary complexity. \\
    \midrule
    Sloppy Delegation (SD) & A component delegates functionality that it could perform internally to other components, indicating an inappropriate separation of concerns. \\
    \midrule
    Co-change Coupling (CC) & Components change together frequently, indicating inappropriate modularity.\\
    \bottomrule
    \end{tabular}
  \label{tab:smell_definition}
  \vspace{-2mm}
\end{table}

The recovered architectures and detected smells across system versions are then passed to \moduleCA~to enable the mapping of artifacts obtained from both  \moduleAR~and \moduleIC.

\subsection{\tsar's Concern-Architecture Mapping (\moduleCA)}
\label{sec:method_mapping}

Given the classified issues from \moduleIC~and recovered architecture and detected smells from \moduleAR, \moduleCA ~links each classified issue (i.e., sustainability concern) to its associated architectural delta(s) and smell(s), revealing how sustainability concerns correlate with architectural evolution and decay. 
\moduleCA ~achieves this in two phases:

\subsubsection{Labeling Commits and Issues with Versions}

\moduleCA~first fetches all \emph{commits}, \emph{issues}, and \emph{version tags} (e.g., $v2.6.3$) via the GitHub API. It then builds a version tree by ordering tags chronologically and pairing each parent-child version.
For each parent-child pair, \moduleCA~compares their commit history and assigns the child version tag to all commits between these two versions.
Finally, \moduleCA~retrieves all commits under each issue, locates the merge commit (i.e., the last commit that resolves the issue), and inherits that commit's version tag to the corresponding issue.

In the example from Fig.~\ref{fig:workflow}, $v2.6.2$ is the parent version of $v2.6.3$. Accordingly, \moduleCA~assigns $v2.6.3$ to all commits between these two tags (including cec7918, 9f76ecc, and dbe9b5c). By examining all commits associated with issues \#687, \#688, and \#690 (e.g., \#688 includes three commits, with 9f76ecc being the merge commit) and the versions assigned to their merge commits, \moduleCA~confirms that the merge commits are all labeled with $v2.6.3$. Consequently, \moduleCA~ flags issues \#687, \#688, and \#690 as resolved in $v2.6.3$.

\subsubsection{Mapping Deltas to Issues}

 \looseness-1 Architecture-Issue Mapper (recall Fig.~\ref{fig:framework}) fetches each issue’s linked patch data via the GitHub API and compares  architectures recovered by \moduleAR~before and after the issue resolution using the version tags obtained from the previous phase.
The comparison algorithm, inspired by previous studies~\cite{2004-mojo-architecture-compare, 2015-le-empirical}, computes the minimum-cost flow matching between components in two architectures, yielding minimal  deltas. 
For example, \texttt{Component 1} in $v2.6.2$ is matched to \texttt{Component 1} in $v2.6.3$ and \texttt{PropertyRepository.ss} is identified as a new component since this produces the smallest change between the two versions.

After matching components in the two architectures, the mapper identifies architectural deltas in the manner introduced by previous studies~\cite{2018-RecovAr, 2018-issue-decision}: the additions, removals, moves of system files in each  component, as well as newly added and removed components. Additionally, we  include added and removed file dependencies in deltas to address the limitation of previous studies (recall Section~\ref{sec:background_traceability}). In our example from Fig. 2, \texttt{PropertyRepository.ss} is marked as a new component, and the files it comprises are marked as additions to that component. The new dependencies accompanying \texttt{ArchaiusType.java} are marked as dependency changes.

With all architectural deltas identified, the mapper determines which deltas are associated with each issue by matching the files modified in the issue’s patch data to the files involved in each architectural delta. Concretely, for every delta (e.g., component addition, file move, dependency change), the mapper checks whether any file referenced by that delta also appears in the issue’s patch. If there is an overlap, the delta is linked to that issue. For instance, in Fig.~\ref{fig:workflow}, issue \#687 introduces \texttt{ArchaiusType.java}, and this file appears in the architectural deltas that add the new component \texttt{PropertyRepository.ss}; therefore, these deltas are mapped to issue \#687. Issues \#688 and \#690 also modify files that participate in specific deltas, and are correspondingly linked to those deltas (depicted with red arrows). 


\jin{Following para rewritten}
Similarly,~\moduleCA compares the architectural smells between each version pair (obtained from~\moduleAR) and matches them to issues based on their involved components and files. For example, in Fig.~\ref{fig:workflow}, comparing $v2.6.2$ and $v2.6.3$ reveals a \emph{new} dependency cycle involving \texttt{PropertyRepository.ss}, \texttt{Component 1}, and \texttt{Component 2}. \moduleCA then checks the files within these components against the issue patch data between $v2.6.2$ and $v2.6.3$. In this case, it finds that the newly added \texttt{ArchaiusType.java} belongs to one of the components in the cycle. \moduleCA thereby links the issues that modify \texttt{ArchaiusType.java} (\#687 and \#688) to the smell, and thus to the corresponding sustainability concerns.


\neno{Hmm, I am probably misunderstanding something: Which part of {\tsar} is doing the identifying? I thougth it was \moduleAR.}
\neno{Aren't they already identified by \moduleAR? Or is this something different?}
\neno{These are two issues (so, at the least should be ``that are involved''). I feel like more elaboration of the example would also help.}

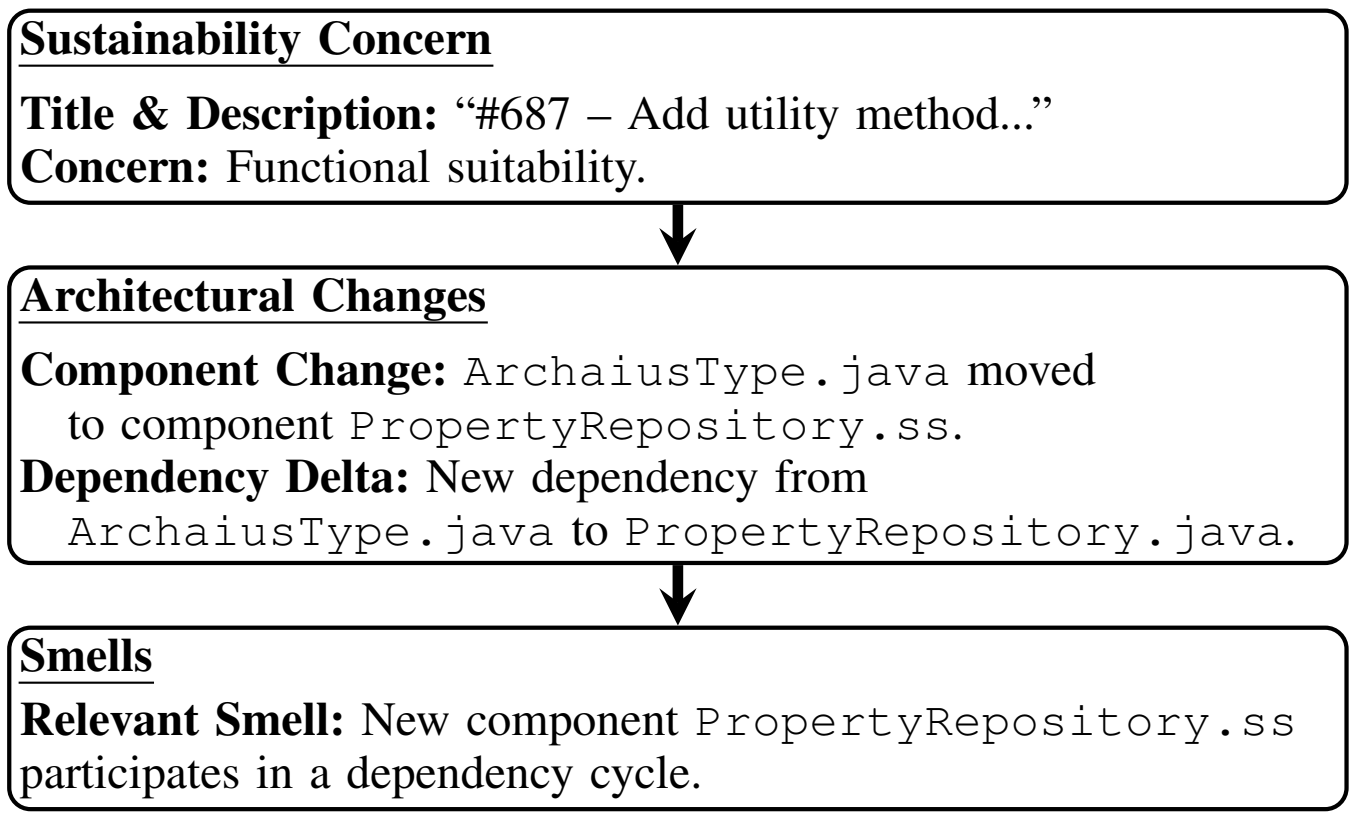
\begin{figure}[t!]
\centering
{\small
\begin{tikzpicture}[
  node distance=0.1cm,
  box/.style={
    rectangle, rounded corners,
    draw=black, thick,
    align=left,
    inner sep=2pt,
    text width=0.48\textwidth
  },
  thickarrow/.style={
    ->,
    line width=2pt,        
    >=stealth              
  }
]

\node[box] (concern) {
  \uline{\textbf{Sustainability Concern}}\\[4pt]
  \textbf{Title \& Description:} ``\#687 – Add utility method...''\\
  \textbf{Concern:} Functional suitability.
};

\node[box, below=0.4cm of concern] (changes) {
  \uline{\textbf{Architectural Changes}}\\[4pt]
  \textbf{Component Change:} \texttt{ArchaiusType.java} moved \\
  \hspace*{1em}to component \texttt{PropertyRepository.ss}.\\
  \textbf{Dependency Delta:} New dependency from\\
  \hspace*{1em}\texttt{ArchaiusType.java} to \texttt{PropertyRepository.java}.
};

\node[box, below=0.4cm of changes] (smells) {
  \uline{\textbf{Smells}}\\[2pt]
  \textbf{Relevant Smell:} New component \texttt{PropertyRepository.ss} participates in a dependency cycle.
};

\draw[thickarrow] (concern) -- (changes);
\draw[thickarrow] (changes) -- (smells);

\end{tikzpicture}
}
\vspace{-5mm}
\caption{Example Trace Output Generated by \moduleCA}
\label{fig:concern-to-smell}
\vspace{-5mm}
\end{figure}

After linking issues to both architectural deltas and smells, ~\moduleCA~outputs a detailed trace linking sustainability concerns to their architectural deltas and smells. In turn, these artifacts are fed into our empirical analysis (Section~\ref{sec:result}).  \neno{Can we show some (partial?) data that is the ouptut of this process for the example system? As we got closer to the end of section, there are more general statements and fewer illustrations with examples...}{
 Fig.{~\ref{fig:concern-to-smell}} shows the output for one specific example (\#687) that illustrates its identified concern ({\moduleIC}), architectural changes ({\moduleAR}), and associated smell ({\moduleCA}).} 

 Given such trace data for all issues, we can quantify how likely a given sustainability concern is to impact architecture. Such measurements directly enable empirical studies of the relationship between sustainability concerns and architectural evolution and decay. This can help to prioritize design or maintenance actions based on concern-specific impact patterns.

%% file: sections/evaluation.tex
\section{Evaluation Setup}
\label{sec:evaluation}
The evaluation is guided by answering the following research questions:

\label{sec:eval_rqs}
\begin{itemize}
  \item \textbf{RQ1:} \emph{How accurately can the LLM-based classifier identify sustainability concerns in issues?} This RQ evaluates \tsar's classification performance, using metrics such as precision and recall, against the manually labeled issues. 
  \item \textbf{RQ2:} \emph{To what extent do issues with sustainability concerns correspond to architectural changes?} Here we investigate the frequency and nature of architectural modifications when sustainability concerns are addressed. This explores the traceability link between high-level concerns and concrete architectural deltas.
  \item \textbf{RQ3:} \emph{How do sustainability concerns relate to architectural smells?} This question examines whether issues raised with sustainability in mind tend to introduce or mitigate architectural smells. It helps to clarify how sustainability concerns correlate with architectural decay.
\end{itemize}

These research questions reflect our dual goals: validating \tsar’s classification accuracy (RQ1) and using \tsar to study concern-architecture traceability (RQ2, RQ3).

\subsection{Subjects Selection and Extraction}
\label{sec:eval_data_selection}
\input{Tables/project_stats}
\label{sec:eval_project_data}

To support our evaluation, we selected 12 open-source Java projects from GitHub (Table~\ref{tab:project_stats}), spanning Apache, Netflix, Google, and Airbnb. 
Project selection followed the practical criteria: 
(1) \textit{language consistency} to ensure compatibility with existing architecture recovery tools; 
(2) \textit{rich version histories}, comprising at least 50 tagged releases, to enable meaningful longitudinal analysis; and 
(3) \textit{high issue volume}, comprising at least 500 issues, to provide sufficient data for sustainability concern classification. 
For each project, we collected three categories of artifacts via the GitHub API: 
(1)~all tagged source-code snapshots for architectural recovery (Section~\ref{sec:method_recovery}); 
(2)~issue metadata, including descriptions and timeline events (developer comments and linked commits) for classification (Section~\ref{sec:method_classification}) and concern-architecture mapping (Section~\ref{sec:method_mapping}); 
and (3)~full patch data for architectural delta and smell analyses (Section~\ref{sec:method_mapping}). 
In total, our dataset comprises 84{,}647 issues, 2{,}447 versions, and 38{,}960 commits.

\subsubsection{Sustainability Concern Filtration and Ground Truths}
\label{sec:eval_validation_data}

To determine which of the twelve sustainability concerns defined in ISO/IEC standards~\cite{ISO25010-2023, ISO25019-2023} are sufficiently represented and reliably identifiable in issue reports, we manually annotated a stratified random sample of 500 issues ($\approx 20\%$). 
The sample was drawn from the 2{,}548 architecture-relevant issues extracted by \tsar (Section~\ref{sec:method}), with stratification ensuring proportional representation across projects.

Two independent coders applied a unified coding scheme~\cite{2020-connor-intercoder-classification}, resolving disagreements through discussion. 
This yielded ground-truth labels that allowed us to assess: 
(1)~whether each concern is identifiable solely from issue text; 
(2)~whether its prevalence supports statistically meaningful evaluation; and 
(3)~whether inter-rater agreement is sufficient to serve as a reliable ground truth.
\input{Tables/frequency}

\looseness=-1
Table~\ref{tab:frequency} reports the prevalence and Cohen’s~$\kappa$\footnote{Cohen’s $\kappa$ measures chance-adjusted agreement; $\kappa{>}0.8$ typically indicates near-perfect agreement~\cite{Cohen_1960}.} for each sustainability concern. For every concern, we compute a binary $\kappa$ score indicating whether that concern is present in an issue or not. The reported $\kappa$ values are calculated using the finalized labels \textit{after} coder discussion.
We exclude concerns that appear in 5\% or fewer of the annotated issues (i.e., 25 or fewer instances in a 500-issue sample). 
At such low prevalence, Cohen’s~$\kappa$  becomes statistically unstable and highly sensitive to coder disagreements~\cite{1990_feinstein_high_agreement_low_kappa}. 
Among the concerns, four -- \emph{functional suitability}, \emph{performance efficiency}, \emph{reliability}, and \emph{maintainability} -- occur with sufficient frequency (8\%-46\%, or roughly 40-230 positive instances) to support statistically reliable analysis. 

\subsubsection{Issue Text Preprocessing}
\label{sec:eval_preprocessing}

We applied a lightweight preprocessing pipeline to reduce noise in the natural language content: the pipeline removes Markdown syntax, replaces large code and log blocks with placeholders, anonymizes low-level identifiers (e-mail addresses, commit hashes, URLs), filters boilerplate and bot-generated messages, deduplicates repeated lines, and collapses excess whitespace. 
To satisfy the LLM context window, texts longer than 12{,}000 characters are truncated using a head-tail budgeting strategy. 
The resulting text retains descriptive content without overwhelming the classifier with mechanical artifacts.


\subsubsection{Version Exclusions}
\label{sec:eval_version_exclusion}
To preserve the interpretability of co-change coupling smells (CC), we exclude {exceptionally large} version transitions whose commits modify more than 300 files. 
Such transitions typically represent bulk refactorings, formatting sweeps, or merge integrations that inflate co-change signals without reflecting meaningful architectural change. 
The 300-file cutoff follows common practice in GitHub tooling and serves as a practical boundary for distinguishing unusually large, noisy versions.
We further excluded release-candidate tags and versions whose commit histories diverged from the mainline. 
After filtering, 1{,}161 of the 2{,}447 versions remain. 


\subsection{Experimental Design}
\label{sec:eval_design}

\subsubsection{LLM Selection and Configuration}
\label{sec:llm_config}
\looseness=-1
We selected OpenAI's ChatGPT-5.1 due to its strong instruction-following behavior, high stability across classification runs, and superior semantic reasoning in zero- and few-shot settings~\cite{openai_gpt51_system_card_2025}.
We used ChatGPT-5.1 (Auto) model through the browser interface (December 2025). Although the environment included optional capabilities (Web Search, Canvas, Image Generation), none were used during classification. 
No fine-tuning, retrieval-augmented generation, or external tools were applied.
To comply with API token limits and budget, we used dynamic batching: issues were grouped into batches of up to 20  (maximum 40~KB total input), reducing request number while retaining ChatGPT response quality.

\subsubsection{Issue Classification}

To evaluate the performance and robustness of our classifiers, we follow a three-step procedure: 

\mypara{(i) Prompt Variants.}
For each sustainability concern, we design three prompt variants that differ in the amount of contextual information provided to the model (Section~\ref{sec:method_classification}):
\begin{itemize}

    \item \textit{R+D (baseline)} -- basic classification rules (R) together with only the definition (D) of the specific concern being classified.
    \item \textit{R+D+T} -- baseline (R+D) + issue timeline (T) information (developer comments and commits).
    \item \textit{Full+DR} -- basic classification rules and definitions of all concerns (Full) + disambiguation rules (DR) for richer contextual guidance.
\end{itemize}

\mypara{(ii) Inter-rater Reliability (IRR) Test.}
To assess output stability, we ran three independent ChatGPT-5.1 classification sessions for each concern on the 500-issue labeled set and computed Fleiss’~$\kappa$.\footnote{Fleiss’ $\kappa$ generalizes Cohen’s $\kappa$ to assess agreement among multiple raters~\cite{fleiss1971measuring}.} 
We then aggregated the three predictions per issue via majority vote to obtain a stable consensus label for each prompt variant.

\mypara{(iii) Evaluation Metrics.}
To measure classification quality (Section~\ref{sec:method_classification}), we compared these majority-vote predictions with the manually validated labels for the same 500 issues (Section~\ref{sec:eval_data_selection}), computing precision (P), recall (R), and F1:
\[
\text{P} = \frac{\mathrm{TP}}{\mathrm{TP} + \mathrm{FP}}, \qquad
\text{R} = \frac{\mathrm{TP}}{\mathrm{TP} + \mathrm{FN}}, \qquad
\text{F1} = \frac{2 \cdot \text{P} \cdot \text{R}}{\text{P} + \text{R}},
\]
where TP, FP, and FN denote true positives, false positives, and false negatives, respectively.


After identifying the best-performing prompt variant, we applied it to classify all 2{,}548 architecture-relevant issues. 
Because ChatGPT may exhibit minor nondeterminism across sessions, the three-run majority-vote strategy is used only during evaluation to measure stability. 
For the full dataset, we use a single run of the selected prompt variant; the stability analysis on the labeled set provides evidence that residual nondeterminism does not materially affect downstream architectural analyses. 
The resulting concern labels serve as input for the architectural delta analysis (RQ2) and the concern-smell correlation analysis (RQ3).

\subsubsection{Concern-Architecture Mapping}

To answer RQ2, we evaluate how frequently each sustainability concern appears in architecture-relevant issues and how strongly it is associated with architectural changes. 
For each project and for the dataset as a whole, we compute the proportion of issues labeled with each concern among all 2{,}548 architecture-relevant issues, allowing per-project and cross-project comparisons of concern prevalence. 
Then, restricting to issues that carry a given concern, 
we quantify the architectural deltas detected by \moduleCA, including dependency additions/removals as well as file additions, removals, or movements across components. 
For each concern, we compute the average counts of these delta types per issue. 
These measures jointly characterize the prevalence of each concern and the typical magnitude of architectural change with which it co-occurs. 

\subsubsection{Concern-Smell Correlation}

To answer RQ3, we examine whether issues containing particular sustainability concerns are associated with architectural smell introductions or removals. 
Using the outputs of the \moduleCA module, we construct a $2{\times}2$ contingency table for each concern-smell pair and apply Fisher’s Exact Test\footnote{Fisher’s Exact Test assesses associations between two binary variables in a $2{\times}2$ table and is appropriate for small or imbalanced datasets~\cite{fisher1922interpretation}.} to assess statistical significance.
We also compute odds ratios to quantify the strength and direction of each association. 
This procedure enables a statistical characterization of the relationships between sustainability concerns and architectural smells.

%% file: Tables/project_stats.tex
\begin{table}[t]
  \centering
  \caption{Project Statistics (as of November 2025)}
  \label{tab:project_stats}
  \begin{threeparttable}
    \begin{tabular*}{\columnwidth}{@{\extracolsep{\fill}}lrrr}
      \toprule
      \textbf{Project}  & \textbf{Versions} & \textbf{Commits} & \textbf{Issues} \\
      \midrule
      Netflix\//Archaius~\cite{netflix_archaius}          & 175   &  779  &  759  \\
      Netflix\//Conductor~\cite{netflix_conductor}         & 391   & 3,317 & 3,895 \\
      Netflix\//Eureka~\cite{netflix_eureka}            & 283   & 1,705 & 1,601 \\
      Netflix\//Hollow~\cite{netflix_hollow}            & 346   & 1,250 &   773 \\
      Netflix\//Ribbon~\cite{netflix_ribbon}            &  99   &   909 &   524 \\
      Netflix\//Spectator~\cite{netflix_spectator}         & 252   & 2,031 & 1,217 \\
      Apache\//Hudi~\cite{apache_hudi}               & 115   & 6,837 & 17,459\\
      Apache\//Dubbo~\cite{apache_dubbo}              & 157   & 8,611 & 15,801\\
      Apache\//Skywalking~\cite{apache_skywalking}         &  65   & 8,387 & 5,536 \\
      Google\//Auto~\cite{google_auto}               &  96   & 2,042 & 2,004 \\
      Google\//Guava~\cite{google_guava}              & 120   & 7,123 & 8,100 \\
      Airbnb\//Lottie-android~\cite{airbnb_lottie_android}     & 132   & 1,668 & 2,647 \\
      \midrule
      Total                       & 2,447 &38,960 & 84,647\\
      \bottomrule
    \end{tabular*}
    \begin{tablenotes}[para,flushleft]
      \footnotesize
      \textbf{Project descriptions:} 
      Archaius provides dynamic configuration management; 
      Conductor orchestrates microservice workflows; 
      Eureka provides service discovery and failover; 
      Hollow is an in-memory dataset management framework; 
      Ribbon offers RPC-level load balancing; 
      Spectator provides metrics instrumentation. 
      Hudi enables transactional data lake and lakehouse processing with incremental upserts; 
      Dubbo is a multi-language RPC and microservices framework with rich governance features; 
      SkyWalking offers distributed tracing, metrics, and APM observability for cloud-native systems; 
      Google Auto provides annotation-based code generation utilities for Java (builders, value types, services); 
      Guava supplies high-performance core Java utilities including collections, caching, I/O, and concurrency; 
      lottie-android renders lightweight JSON-based vector animations natively on Android.
    \end{tablenotes}
  \end{threeparttable}
  \vspace{-3mm}
\end{table}

%% file: Tables/frequency.tex
\begin{table}[t]
\centering
\caption{Inter-rater Agreement per Sustainability Concern (500 Issues)\sadra{Number and Rate can be merged into one column: Frequency}}
\begin{tabular}{lccc}
\toprule
\textbf{Concern} & \textbf{Number} & \textbf{Rate (\%)} & \textbf{Cohen’s $\kappa$} \\
\midrule
\textbf{Functional Suitability} & \textbf{231} & \textbf{46.20 }& \textbf{0.92} \\
\textbf{Performance Efficiency} & \textbf{40 }& \textbf{8.00} & \textbf{0.96 }\\
Compatibility & 18 & 3.60 & 0.81 \\
Interaction Capability & 2 & 0.40 & 0.50 \\
\textbf{Reliability} & \textbf{69 }& \textbf{13.80} &\textbf{ 0.86} \\
Security & 1 & 0.20 & 0.50 \\
\textbf{Maintainability} & \textbf{81} & \textbf{16.20} &\textbf{ 0.84} \\
Flexibility & 4 & 0.80 & 0.80 \\
Safety & 0 & 0.00 & --- \\
Beneficialness & 1 & 0.20 & 1.00 \\
Freedom from Risk & 0 & 0.00 & --- \\
Acceptability & 2 & 0.40 & 1.00 \\
\bottomrule
\end{tabular}
\label{tab:frequency}
\vspace{-3mm}
\end{table}

%% file: sections/results.tex
\section{Results}
\label{sec:result}

\subsection{RQ1: How accurately can the LLM-based classifier identify sustainability concerns in issues?}
\label{sec:results_rq1}

\subsubsection{Classifier Stability and Evaluation}
Table~\ref{tab:classification_performance} reports the performance of the three prompt variants (Section~\ref{sec:eval_design}) on the 500-issue labeled test set. 
Across all four sustainability concerns, ChatGPT-5.1 achieves substantial to near-perfect stability across independent runs (Fleiss’~$\kappa$ between 0.84 and 0.92), confirming that the model behaves consistently despite mild nondeterminism. 
Recall is consistently high (typically above~80\%), indicating that the classifier rarely misses issues that truly contain a concern. 
Precision varies more across prompts -- particularly for Performance efficiency and Reliability -- but improves substantially when richer contextual information is included. 
Overall, the \textit{Full+DR} prompt achieves the best balance of precision and recall, yielding the highest F1 scores for all concerns. 
In contrast, the Timeline variant produces lower F1 scores across all concerns compared to both R+D and Full+DE, indicating that adding historical context in this form does not improve classification accuracy.

\input{Tables/classification}
\input{Tables/concerns_by_project}

\subsubsection{Classifier Behavior at Scale}
After selecting the best-performing prompt, we applied the classifier to all 2,548 architecture-relevant issues across the 12 projects. 
Table~\ref{tab:concern-project} summarizes the proportion of issues in each project that contain each sustainability concern
Functional suitability is the most frequently occurring concern across most projects (ranging from 26.87\% to 59.69\%), followed by Maintainability and Reliability. 
Performance efficiency is less common overall, although it appears prominently in several projects (e.g., Guava, Spectator). 
The per-project variation indicates that different systems emphasize different aspects of sustainability in their issue discussions, underscoring the importance of project context when interpreting concern distributions.

\looseness=-1
The LLM-based classifier identifies sustainability concerns with high accuracy, achieving substantial stability and strong recall across all four concern types. 
These results demonstrate that the classifier is reliable enough to support downstream analyses of architectural change (RQ2) and architectural smells (RQ3).


\subsection{RQ2: To what extent do issues with sustainability concerns correspond to architectural changes?}
\label{sec:results_rq2}

\subsubsection{Architectural Change Magnitudes Across Concern Types}
Table~\ref{tab:concern_architectural_delta} reports the average architectural deltas associated with issues in each concern group, including file-level structural changes and added or removed dependencies. Across all concern types, issues classified with sustainability concerns correspond to non-trivial architectural modifications.

Maintainability issues exhibit the largest architectural footprint, with an average of {19.53} file deltas, {17.44} added dependencies, and {7.27} removed dependencies per issue. This is substantially higher than all other sustainability categories and indicates that changes motivated by maintainability concerns tend to introduce widespread structural adjustments.

\looseness=-1
Performance efficiency issues also correspond to elevated architectural activity, averaging more than 10 file deltas and 11 added dependencies per issue. These changes are larger than those for functional suitability, reliability, and issues with no sustainability concern, suggesting that performance efficiency-related concerns frequently require more extensive architectural modification.

Issues with functional suitability and reliability show smaller architectural impacts on average, although both still exceed zero. This confirms that issues related to these two concerns routinely involve some architectural change.

Issues without any detected sustainability concern (“NC”) exhibit moderate levels of architectural change, often exceeding the averages for functional suitability and reliability. Upon closer inspection, a substantial portion of issues in this category consist of reverts, rollbacks, or issues with insufficient documentation (e.g., one- or two-word reports), with a smaller portion belonging to infrequent concern types not included in our four-category classification. Because these issues do not represent a coherent conceptual group, their architectural deltas can not be interpreted as a unified trend.

\jin{new para above}\neno{We need to say something about this. In some ways it's a counter-intuitive result (no sustainability concerns yet bigger architectural changes than two in all cases and one more in some cases). One interpretation is that architectures can change for many different reasons, of which sustainability is only one. But to give a more in-depth interpretation, you'd need to take a look at least at a subset of the issue--architecture data and say something about what some of the relevant changes and reasons for them are across the 12 systems.}

\input{Tables/architectural_delta}

\saad{ignore till here for space..} \neno{I don't think this last sentence says much. The more important conclusion may involve addressing the previous comment.} 

\subsection{RQ3: How do sustainability concerns relate to architectural smells?}
\sadra{nice transition here could be to start from the fact that mainiatiblity causes the largest change but how/good bad changes are > so we look into smells ...}

\label{sec:results_rq3}
\input{Tables/smell_sustainability}

\subsubsection{Concern-Smell Associations}

\jin{fixed} \neno{I suggest dividing the table into two groups of columns, one for addition and the other for removal of smells.}
Table~\ref{tab:sustainability_smell} reports the associations between sustainability concerns and architectural smell introduction or removal, based on Fisher’s exact tests. Bold values indicate statistically significant relationships ($p~<~0.05$).

\looseness=-1
For functional suitability, we observe several significant associations with dependency-related decay. Functional issues are more likely to coincide with the \emph{introduction} of dependency cycle smells (DC~(+), odds ratio $1.25$, $p=0.01$) and less likely to coincide with their \emph{removal} (DC~(–), odds ratio $0.38$, $p<0.001$). They are also less likely to coincide with the removal of co-change coupling smells (CC~(–), odds ratio $0.53$, $p=0.008$). These patterns indicate that functional suitability concerns tend to coincide with the persistence or emergence of certain architectural smells, especially those related to cyclic or coupled structures. {We observed that functionality-driven changes often prioritize delivering new or correcting incorrect behavior over structural refactoring. As a result, developers may modify or extend existing components in ways that inadvertently introduce new couplings or leave existing decay unaddressed.}

\looseness=-1
Performance efficiency issues show a contrasting pattern. They are significantly less likely to coincide with the introduction of dependency cycle smells (DC~(+), odds ratio $0.64$, $p=0.001$) and link overload smells (LO~(+), odds ratio $0.72$, $p=0.02$), and more likely to coincide with the removal of link overload smells (LO~(–), odds ratio $2.03$, $p=0.005$). This suggests that PF-oriented changes often avoid introducing specific architectural smells, particularly those tied to excessive coupling or overloaded dependencies. {We observed that PF improvements frequently require developers to examine execution paths, data flows, and dependency structures in detail. This increased architectural attention may naturally lead to the elimination of inefficient or overly coupled designs, implicitly promote architectural quality in effect.

\looseness=-1
For reliability, the associations reflect conservative architectural evolution. Reliability issues are significantly less likely to coincide with the introduction of unused interface smells (UI~(+), odds ratio $0.45$, $p=0.002$) and co-change coupling smells (CC~(+), odds ratio $0.55$, $p=0.04$). This indicates that reliability-driven changes tend to avoid modifying architecture in ways that introduce new decay. We observed that reliability issues often target error handling or robustness fixes, which are typically localized rather than broad structural changes, resulting in change patterns that preserve the structure and avoid introducing new smells.

\neno{Why might that be?}


\looseness=-1
Maintainability issues, unsurprisingly, exhibit the strongest and broadest associations with smell cleanup. They are significantly more likely to coincide with the \emph{removal} of several smell types, including dependency cycles (DC~(–), odds ratio $2.74$, $p=0.0005$), link overload (LO~(–), odds ratio $2.24$, $p<0.001$), and co-change coupling (CC~(–), odds ratio $2.55$, $p=0.0003$). They are also less likely to coincide with the introduction of dependency cycles (DC~(+), odds ratio $0.72$, $p=0.005$). For unused interfaces (UI), interestingly, maintainability issues are more likely both to introduce UI smells when none existed in the previous version (UI~(+), odds ratio $1.48$, $p=0.003$) and to remove them when they were present (UI~(–), odds ratio $2.20$, $p<0.001$), reflecting the bidirectional impact of refactoring-heavy modifications.
We observed that maintainability issues tend to refactor code which may either create new UI smells as an intermediate effect of reorganizing code, or remove them as part of systematic cleanup, explaining the simultaneous associations with both UI introduction and removal.


\looseness=-1
Issues without explicit sustainability concerns (NC) exhibit no significant correlations with smell introduction or removal, indicating an overall neutral architectural posture. This is consistent with the heterogeneous nature of these issues (often rollbacks, minor adjustments, or sparsely documented tasks), which do not systematically influence architectural decay.

\saad{ignore till here for space..} 
\neno{I agree with removing this last sentence. The one overarching conclusion we might draw from this is that functional suitability tends to deal with features (and typically addition, since features rarely get sout in practice). But the accuracy of that statement depends on the issue data. Another thing that would be helpful here is to take a look at the trends for your ``none'' category from Table VI: If the smell rates do not differ significantly between sustainability-related issues and any random set of issues, then that calls into question the need to have {\tsar} in the first place; but if they do, then you got something truly interesting!}
\jin{The most issues under ``None'' categories are reverts/rollback or issues with insufficient documentations (e.g., one or two words), a small number of them are under other minor categories. Examining them for this statistic significance does not really yield meaningful conclusions.}\neno{There are so many of them, so that's a potential concern. But a bigger issue is that you need to compare your results and the conclusions you draw against some sort of baseline. There are thousands of systems will millions of issues out there. In those systems, a big subset (i.e., a colossal number of issues), will have little to nothing to do with sustainability, right? Is addressing those issues more or less likely to mess up your architecture than addressing the sustainability-relevant ones? This, to me, is the big question, or at least one of the big questions.}
\jin{added rows for no-concern issues}

\vspace{-1mm}

%% file: Tables/classification.tex
\begin{table}[t]
  \centering
  \caption{Classification performance across prompting strategies}
  \label{tab:classification_performance}
  \begin{threeparttable}
    \begin{tabular*}{\columnwidth}{@{\extracolsep{\fill}}llcccc}
      \toprule
      \textbf{Concern} & \textbf{Variant} & $\boldsymbol{\kappa}$ & \textbf{P (\%)} & \textbf{R (\%)} & \textbf{F1 (\%)} \\
      \midrule
    
      \multirow{3}{*}{\makecell[l]{Functional\\(FS)}}
        & R+D+T   & 0.84 & 64.79 & 90.87 & 75.65 \\
        & R+D     & \textbf{0.88} & 68.40 & \textbf{92.53} & 78.66 \\
        & Full+DR & 0.84 & \textbf{82.20} & 80.50 & \textbf{81.34} \\
      \midrule
    
      \multirow{3}{*}{\makecell[l]{Performance \\efficiency\\(PF)}}
        & R+D+T   & 0.88 & 60.32 & 90.48 & 72.38 \\
        & R+D     & \textbf{0.92} & 78.00 & \textbf{92.86} & 84.78 \\
        & Full+DR & 0.91 & \textbf{82.98} & \textbf{92.86} & \textbf{87.64} \\
      \midrule
    
      \multirow{3}{*}{\makecell[l]{Reliability\\(RL)}}
        & R+D+T   & 0.76 & 47.48 & 86.84 & 61.40 \\
        & R+D     & 0.78 & 59.32 & \textbf{92.11} & 72.16 \\
        & Full+DR & \textbf{0.84} & \textbf{78.48} & 81.58 & \textbf{80.00} \\
      \midrule
    
      \multirow{3}{*}{\makecell[l]{Maintainability\\(MT)}}
        & R+D+T   & 0.78 & 74.07 & 72.29 & 73.17 \\
        & R+D     & 0.81 & 74.71 & 78.31 & 76.47 \\
        & Full+DR & \textbf{0.84} & \textbf{89.47} & \textbf{81.93} & \textbf{85.53} \\
      \bottomrule
    \end{tabular*}
    \begin{tablenotes}[para,flushleft]
      \footnotesize

      \textbf{Note}: All metrics are computed independently for each concern in a one-vs-rest setup.
      
    \end{tablenotes}
    \vspace{-3mm}
  \end{threeparttable}
\end{table}

%% file: Tables/concerns_by_project.tex
\begin{table}[h!]
\centering
\caption{Percentage of Issues Containing Each Concern by Project}
\begin{tabular}{lrrrr}
\toprule
\textbf{Project} & \textbf{FS (\%)} & \textbf{PF (\%)} & \textbf{RL (\%)} & \textbf{MT (\%)} \\
\midrule
Archaius       & 55.56 & 11.11 & 11.11 & 11.11 \\
Auto           & 37.30 &  2.05 &  3.28 & 16.80 \\
Conductor      & 38.89 &  8.89 & 16.67 & 16.67 \\
Dubbo          & 40.92 &  8.05 & \textbf{20.21} & 11.99 \\
Eureka         & 38.10 & 10.88 & 17.01 & 12.93 \\
Guava          & 26.87 & \textbf{20.90} & 13.43 & \textbf{28.36} \\
Hollow         & 50.93 & 11.80 & 10.56 & 16.15 \\
Hudi           & 47.90 & 13.77 & 17.96 & 10.78 \\
Lottie-android & \textbf{59.69} &  8.81 & 12.78 &  8.37 \\
Ribbon         & 46.00 &  6.00 & 12.00 & 26.00 \\
Skywalking     & 56.00 &  0.00 & 20.00 &  6.00 \\
Spectator      & 41.28 & 14.98 &  6.73 & 17.74 \\
\bottomrule
\end{tabular}

\label{tab:concern-project}
\end{table}

%% file: Tables/architectural_delta.tex
\begin{table}[t]
\centering
\caption{Average Architectural Deltas per Concern Group}
\label{tab:concern_architectural_delta}
\begin{tabular}{lrrrr}
\toprule
\textbf{Concern} & 
\textbf{\# Issues} &
\textbf{File Deltas} &
\textbf{Added Deps} &
\textbf{Removed Deps} \\
\midrule
FS        & 1143 & 7.87  & 8.71  & 1.95 \\
PF       & 243  & 10.54 & 11.54 & 3.52 \\
RL       & 351  & 5.79  & 5.86  & 1.75 \\
MT   & 353  & \textbf{19.53} & \textbf{17.44} & \textbf{7.27} \\
\midrule
NC              & 712  & 9.78  & 8.39  & 3.80 \\
\bottomrule
\end{tabular}
\begin{tablenotes}[para,flushleft]
      \footnotesize
      \textbf{Note}: Issue counts sum to more than the total (2{,}548) because concerns are not mutually exclusive; an issue may be annotated with multiple concerns.
    \end{tablenotes}
    \vspace{-3mm}
\end{table}

%% file: Tables/smell_sustainability.tex
\begin{table}[t]
\centering
\caption{Concern–Architecture Correlations (Fisher’s Exact Test)}
\label{tab:sustainability_smell}
\renewcommand{\arraystretch}{1.05}
\begin{tabular}{l l c c | l c c}
\toprule
\textbf{Concern} &
\textbf{Smell(+)} & \textbf{OR} & \textbf{p-value} &
\textbf{Smell(–)} & \textbf{OR} & \textbf{p-value} \\
\hline

\multirow{5}{*}{FS}
  & \textbf{DC (+)} & \textbf{1.25} & \textbf{0.01} 
  & \textbf{DC (–)} & \textbf{0.38} & \textbf{$<$0.001} \\
  & LO (+) & 1.13 & 0.14 
  & LO (–) & 0.82 & 0.26 \\
  & UI (+) & 0.86 & 0.33 
  & UI (–) & 0.78 & 0.21 \\
  & SD (+) & 0.91 & 0.32 
  & SD (–) & 0.61 & 0.06 \\
  & CC (+) & 0.73 & 0.08 
  & \textbf{CC (–)} & \textbf{0.53} & \textbf{0.008} \\
\hline

\multirow{5}{*}{PF}
  & \textbf{DC (+)} & \textbf{0.64} & \textbf{0.001} 
  & DC (–) & 1.90 & 0.06 \\
  & \textbf{LO (+)} & \textbf{0.72} & \textbf{0.02} 
  & \textbf{LO (–)} & \textbf{2.03} & \textbf{0.005} \\
  & UI (+) & 1.14 & 0.55 
  & UI (–) & 1.22 & 0.51 \\
  & SD (+) & 0.93 & 0.65 
  & SD (–) & 0.74 & 0.68 \\
  & CC (+) & 1.26 & 0.40 
  & CC (–) & 1.13 & 0.71 \\
\hline

\multirow{5}{*}{RL}
  & DC (+) & 0.99 & 0.91 
  & DC (–) & 0.39 & 0.07 \\
  & LO (+) & 0.88 & 0.31 
  & LO (–) & 0.97 & 1.00 \\
  & \textbf{UI (+)} & \textbf{0.45} & \textbf{0.002} 
  & UI (–) & 0.52 & 0.07 \\
  & SD (+) & 1.11 & 0.43 
  & SD (–) & 0.70 & 0.48 \\
  & \textbf{CC (+)} & \textbf{0.55} & \textbf{0.04} 
  & CC (–) & 0.55 & 0.15 \\
\hline

\multirow{5}{*}{MT}
  & \textbf{DC (+)} & \textbf{0.72} & \textbf{0.005} 
  & \textbf{DC (–)} & \textbf{2.74} & \textbf{0.0005} \\
  & LO (+) & 1.01 & 0.95 
  & \textbf{LO (–)} & \textbf{2.24} & \textbf{$<$0.001} \\
  & \textbf{UI (+)} & \textbf{1.48} & \textbf{0.03} 
  & \textbf{UI (–)} & \textbf{2.20} & \textbf{0.001} \\
  & SD (+) & 1.06 & 0.65 
  & SD (–) & 1.32 & 0.38 \\
  & CC (+) & 1.33 & 0.19 
  & \textbf{CC (–)} & \textbf{2.55} & \textbf{0.0003} \\
\hline

\multirow{5}{*}{NC}
  & DC (+) & 1.01 & 0.96 
  & DC (–) & 1.27 & 0.41 \\
  & LO (+) & 1.03 & 0.75 
  & LO (–) & 0.74 & 0.15 \\
  & UI (+) & 1.20 & 0.24 
  & UI (–) & 0.95 & 0.92 \\
  & SD (+) & 1.03 & 0.80 
  & SD (–) & 1.58 & 0.08 \\
  & CC (+) & 1.40 & 0.07 
  & CC (–) & 1.21 & 0.46 \\
  
\bottomrule
\end{tabular}
\begin{tablenotes}[para,flushleft]
    \footnotesize
    \textbf{Smell (+)}: introduced smell; \textbf{Smell (-)}: removed smell; \textbf{OR}: Odds ratio;\\ \textbf{NC}: no concern identified. \sadra{Smell(-) and Smell(+) can be merged into one column on left; the signs can go up as a multi-column}
\end{tablenotes}
\vspace{-4mm}
\end{table}

%% file: sections/discussion.tex
\section{Lessons Learned and Research Opportunities}
\label{sec:discussion}

Our findings reveal two key insights about using LLMs to identify sustainability concerns and trace them through architectural changes. We discuss these insights and their implications for future sustainability-aware architectural analysis.

\jin{Added A, rewritten B, review required}

\subsection{Prioritization of Concerns and Smells}

{
Our results show that certain files and architectural components are associated with multiple sustainability concerns as well as multiple architectural smells. For example, in Fig.{~\ref{fig:workflow}}, the newly added file \texttt{ArchaiusType.java} is linked to two issues and, consequently, two concerns. 
{\tsar}’s traceability enables developers to determine the files simultaneously implicated in multiple concerns and smells and to recognize the file/component in which architectural decay is concentrated.
The resulting visibility supports a targeted decision-making strategy. Developers can prioritize fixes on files/components where many concerns and smells converge, since these fixes may resolve several concerns and smells at once (e.g., a change that improves functional suitability but also reduces dependency complexity), thereby reducing the number of fixing locations. 
%
More broadly, {\tsar}’s end-to-end traceability enables developers to reason about tradeoffs introduced by sustainability-driven fixes (e.g., adding functionality that improves suitability while increasing coupling that reduces maintainability).
This ability to distinguish high-leverage from low-leverage fixing locations strongly points to {\tsar} as a decision-support framework for sustainable architectural evolution.
}




\subsection{Structured Prompts vs. Raw History}

{
A notable observation from Section{~\ref{sec:results_rq1}} is that adding raw issue timelines ({\textit{R+D+T}}) slightly reduced classification accuracy across all concerns. This is mainly due to the timeline entries that introduce enough noise to dilute the main signal, decreasing precision and stability.
In contrast, prompts that supplied structured semantic guidance ({\textit{Full+DR}}) improved precision while preserving high recall. These prompts provide clear definitions, disambiguation rules, and stepwise instructions. 
Such explicit boundaries guide the model toward the intended interpretation, suggesting that in {\tsar}, LLMs benefit more from targeted semantic framing than from unfiltered historical context.}

\subsection{Design Prospects for \tsar}

Our findings point toward several opportunities to enhance the design of sustainability-aware architectural tools. First, rather than incorporating large quantities of raw contextual data such as timelines, future iterations of \tsar could employ selective or structured retrieval methods, such as Retrieval-Augmented Generation (RAG), to supply only the most relevant project-level information. Second, incorporating system-specific artifacts (API documentation, module structure, dependency graphs) would allow the LLM to ground its concern judgments in the project’s actual architectural structure rather than relying solely on natural-language cues. Third, longitudinal reasoning capabilities may allow future tools to track how sustainability concerns accumulate, recur, or resolve across versions, offering insights into long-term architectural health.
%
Overall, our results show that LLM-based concern classification is feasible, stable, and informative for architectural analysis, but that the effectiveness of such tools depends critically on the quality and structure of the contextual information they receive. 

Beyond improving classification alone, \tsar can be strengthened by integrating complementary architectural recovery techniques. {While ACDC (Section{~\ref{sec:method_recovery}}) provides a robust structural view of the architecture, it does not capture how the semantic responsibilities of components evolve across versions.}\neno{It's unclear why you'd want to do this. Is there a shortcoming of {\tsar} that you didn't elaborate? Is there an inherent issue with using just ACDC? If so, this must be explained before introducing ideas for how you may improve on this.} Prior work shows that architectural structure can be approximated from code semantics and structural patterns~\cite{2011-arc, 2019-sade, 2023-recovery-sarif}. Incorporating such techniques would allow \tsar to extend its traceability beyond structural deltas -- capturing not only which components change, but also how their semantic responsibilities evolve. This would enable \tsar to additionally link issues to emerging semantic shifts, evolving it into a more comprehensive sustainability-analysis framework.

%% file: sections/limitation.tex
\section{Threats to Validity}
\label{sec:limit}
We organize threats to validity following the guidelines of Wieringa et al.~\cite{threats_to_validity}.

\emph{Construct Validity.}
Our study relies on existing architectural recovery and smell detection tooling (ARCADE~\cite{2020-arcade}) and on LLM for classification. 
While the internal mechanisms of these tools are beyond our control, ARCADE has been extensively validated in prior work~\cite{2018-smell-issue, garcia2013comparative, schmitt2020arcade}, and LLM-based issue classification is increasingly established in software engineering~\cite{colavito2024leveraging, aracena2024applying}. 
Another threat arises from the exclusion of more than half of the collected versions. 
This filtering was intentional: many versions correspond to release candidates, divergent development branches, or extremely large commits that distort coupling-based smell detection. 

\emph{Internal Validity.}
This threat mainly stems from prompt design and model interaction. 
Prompt engineering is known to affect LLM behavior~\cite{2020-prompt-engineering-importance}. 
We mitigated this risk by iteratively refining our prompts, comparing performance across three prompt variants (Section~\ref{sec:method_classification}), 
and evaluating stability through inter-rater reliability tests, which demonstrated substantial consistency ($\kappa > 0.8$).

\emph{External Validity.}
This threat concerns generalizability of \tsar and its findings to other projects.
To mitigate this, we selected twelve large, real-world projects spanning multiple domains to enhance representativeness. Although the dataset employed in this study only contains Java-based projects, \tsar's aim is to enable accurate tracing among sustainability concerns, architectural changes, and smells, thus, it is language agnostic and dataset independent.

\emph{Conclusion Validity.}
This threat refers to the manual procedures, including issue annotation and qualitative coding. 
To mitigate this, at least two researchers coded each issue and resolved disagreements through negotiated agreement~\cite{2020-connor-intercoder-classification,garrison2006revisiting}, producing reliable ground-truth labels. 
Moreover, the statistical analyses conducted in the study were based on established techniques (e.g., Fisher’s Exact Test), applied consistently across all concerns and architectural measures.

\vspace{-0.66mm}

%% file: sections/conclusion.tex
\section{Conclusion}
\label{sec:conclusion}
\jin{maybe merge this to previous sections}

\rini{Rini's attempt:} 
In this paper, we introduced \tsar, the first end-to-end LLM-driven architecture sustainability tracer. \tsar's evaluation on 12 software projects demonstrated its ability to identify sustainability concerns and trace their architectural evolution. Our analysis of how these concerns relate to architectural deltas and smells reveals directions for future tools that can tackle the critical problem of sustainability evaluation automatically.

